\documentclass[
onecolumn,
amsfonts,
showpacs,
superscriptaddress,
amsmath,
amssymb,
aps,
longbibliography,
prb,
noeprint
]{revtex4-2}
\usepackage[normalem]{ulem}

\usepackage{bbold}
\usepackage{graphicx}% Include figure files
\usepackage{bm}% bold math
\usepackage[dvipsnames]{xcolor}
\usepackage[english]{babel}
\usepackage{dsfont}
\usepackage{comment}
\usepackage{mathrsfs}
\usepackage{comment}
\usepackage{booktabs}
\usepackage[caption=false]{subfig}
\usepackage[colorlinks,
            linkcolor=BrickRed,%
            citecolor=MidnightBlue,%
            urlcolor=MidnightBlue]{hyperref}

\usepackage{orcidlink}
\newcommand{\be}{\begin{equation}}
\newcommand{\ee}{\end{equation}}

\newcommand{\veff}{v^\eff}

\newcommand{\rhot}{\rho^t}
\newcommand{\rhoh}{\rho^h}

\newcommand{\dr}{{\mathrm{dr}}}
\newcommand{\q}{{\mathrm{q}}}

\newcounter{ls}

\newcommand{\bc}{\begin{center}}
\newcommand{\ec}{\end{center}}
\def\ba#1{\begin{array}{#1}\displaystyle}
\newcommand{\ea}{\end{array}}

\newcommand{\beq}{\begin{equation}}
\newcommand{\eeq}{\end{equation}}
\newcommand{\beqa}{\begin{eqnarray}}
\newcommand{\eeqa}{\end{eqnarray}}

\newcommand{\bi}{\begin{itemize}}
\newcommand{\dd}{{\rm d}}

\newcommand{\eff}{{\rm eff}}

\usepackage{appendix}

\begin{document}

\title{
Hydrodynamic diffusive  correlations in the integrable Non-Linear Schr\"odinger equation}

\author{Maciej Łebek~\orcidlink{0000-0003-4858-2460}}
\affiliation{Faculty of Physics, University of Warsaw, Pasteura 5, 02-093 Warsaw, Poland}
\affiliation{Dipartimento di Fisica e Astronomia, Universit\`a di Bologna and INFN, Sezione di Bologna, via Irnerio 46, 40126 Bologna, Italy}

\author{Miłosz Panfil}
\affiliation{Faculty of Physics, University of Warsaw, Pasteura 5, 02-093 Warsaw, Poland}

\author{Alvise Bastianello~\orcidlink{0000-0003-3441-671X}}
\email{alvise.bastianello@uni-a.de}
\affiliation{Theoretical Physics III, Center for Electronic Correlations and Magnetism,
Institute of Physics, University of Augsburg, D-86135 Augsburg, Germany}

\begin{abstract}
Hydrodynamics yields quantitative predictions for propagation of correlations in many-body nonlinear systems, based on few universal ingredients such as conservation laws and symmetries.
Although in integrable systems the Euler (ballistic) scale dominates correlation functions, the next-to-leading diffusive scale is also determined by hydrodynamics, precisely generalized hydrodynamics (GHD) or the complementary approach of soliton gases.
In this work, we study diffusive scale correlation functions in the repulsive (defocusing) classical non-linear Schr\"odinger equation,  validate such hydrodynamic predictions with ab initio microscopic numerical data and discuss their relevance for realistic photonic experiments.
\end{abstract}

\maketitle

\section{Introduction}

A fundamental challenge of many-body nonlinear physics is the determination of correlations and response functions: a wealth of methods have been devised to fulfill this task, comprising, for example, perturbation theory, field theoretical methods and numerical approaches. Nonetheless, these frameworks often carry --sometimes uncontrolled-- approximations.

Integrable systems stand out as one of the few examples where exact analytical calculations can be carried out directly in the thermodynamic limit~\cite{takahashi2005,Calabrese2016,Bastianello2022,Doyon2025}, and are thus of central interest both for theory and experiments~\cite{Guan2022,Suret2024}.
This augmented analytic insight is made possible by the high dynamical symmetry of these one-dimensional models, which feature an extensive (in the system size) set of local conservation laws $\partial_t {\rm q}_i+\partial_x {\rm j}_i=0$, which severely constrains their phase space --understood as a collection of stable quasi-particle excitations-- and dynamics. In particular, integrable models evade canonical thermalization in favor of more general form of stationary states denoted as generalized Gibbs ensembles (GGEs)~\cite{Rigol2005,Calabrese2016,Langen2015,Bastianello2026}, built on the knowledge of the whole spectrum of conserved charges. When probed through response functions, these systems generally feature dominant ballistic spreading of correlation functions~\cite{Bertini2021,DeNardis2022}, with interesting exceptions in extreme cases~\cite{Ljubotina2017,Bulchandani2021}. Once established the late-time emergence of a ballistic scale in correlation functions, it is natural to systematically investigate how this scale is approached.

Generalized hydrodynamics (GHD)~\cite{Alvaredo2016,Bertini2016,Bastianello2022,Doyon2025}, and the parallel framework of soliton gases~\cite{zakharov1971,El2005,Suret2024} for integrable partial differential equations, are a powerful hydrodynamic framework describing the dynamics of integrable models at large scales, captured by non-linear continuity equation for the local density of state of the quasiparticle excitations. GHD allows to exactly determine non-linear transport coefficients~\cite{Doyon2017,Doyon2018,DeNardis2022} and much more, such as the effect of inhomogeneous couplings~\cite{Yoshimura2014,Bastianello2019Spin,Scopa2026}, quasiparticle instabilities~\cite{Bastianello2019,Koch2021,Horvath2026}, quantum effects~\cite{Ruggiero2020,Urilyon2025}, large deviations~\cite{Myers2020,Doyon2020,DelVecchio2023,Doyon2023}, and aspects of integrability breaking~\cite{Bastianello2021,Bertini2015,Tang2018,Durnin2021,Panfil2023,Bastianello2020,Lebek2025,Biagetti2026}. Central for the scope of this work, is the determination of multipoint correlation functions~\cite{Doyon2018,DeNardis2022}. Here the progress was fueled by the simultaneous development of the thermodynamic form-factors~\cite{DeNardisP2018,Bootstrap_SciPost,milosz_2021} and their bootstrap program~\cite{Bootstrap_JHEP}. Specifically, the two approaches to the dynamic correlation functions were shown to agree on the Euler scale, as reviewed in~\cite{DeNardis2022}.
 Recently, the microscopic derivation of the Euler scale GHD equations was shown for the Calogero-Sutherland gas~\cite{Bulchandani:2026ctk}.

Already shortly after the introduction of GHD, relentless efforts have been dedicated to go one step beyond the Euler scale, and access diffusion.
This challenge started with the determination of diffusion constants through a direct analysis of form-factor expansions for the Onsager matrix~\cite{DeNardis2018}, later retrieved by a kinetic picture~\cite{Gopalakrishnan2019,Medenjak2020} which highlighted the anomalous nature of diffusion in integrable systems. Diffusion emerges as the random fluctuations in the cumulative scattering shift piled by a tracer quasiparticle moving across the background of other modes, a mechanism that has been dubbed \emph{convective diffusion}~\cite{Medenjak2020}.
Until recently, the diffusive scale has been described by adding a local diffusive term (i.e. involving second-order spatial derivatives) to the otherwise Eulerian (only first-order derivatives) GHD~\cite{DeNardis2018}, in a nonlinear generalization of Fickian diffusion. However, this formulation has proven to be incorrect in the highly-nonlinear regime~\cite{Hubner2025}, where emergent long-range correlations should be included; and in the linear regime beyond two point dynamical correlation functions, where Fick diffusion is no longer appropriate and should be consistently replaced by convective diffusion~\cite{ferrari2024,aggarwal2026,krajnik2026}. It is fair to admit that a fully comprehensive theory of diffusion in integrable systems, encompassing non-linearities, anomalous fluctuations and inhomogeneous couplings, is yet to be formulated.

In this quest, numerical validation of hydrodynamic predictions is invaluable. Albeit much emphasis has been put on quantum systems, large scale simulations are notoriously hard in that setting, and thus classical integrable systems emerge as a profitable testbed. So far,  diffusive scales have been prominently studied on a paradigmatic toy model: the hard-rod gas~\cite{Cao2018,Singh2024,Hubner2025,chahal2026}. Even though this system possesses the basic features common to all integrable systems, it is on the other hand a rather simplified realization, and this can lead to misinterpret peculiar behavior as general. In particular, it is worth remarking that the emergent hydrodynamic picture --i.e. quasiparticle excitations experiencing shift upon scattering-- is already engineered at the microscopic level in these systems, with no residual dynamical effects.

A good compromise between complexity and simulability is offered by integrable partial differential equations, such as the Nonlinear Schr\"odinger (NLS) equation~\cite{novikov1984theory}. In this strongly non-linear integrable model, hydrodynamic modes coexist with non-hydrodynamic (microscopic) relaxation scales, and modes encompass delocalized radiation or extended solitons, experiencing complex microscopic dynamics. In this case, the kinetic picture of scattering quasiparticles is an \emph{emergent} property. Besides the aforementioned theoretical reasons to investigate diffusive scales in the NLS equation, there are also very practical motivations. Indeed, the NLS equation is a paradigmatic model describing a wealth of experiments, ranging from water waves~\cite{Hasimoto1972}, optical fibers~\cite{Suret2024}, and weakly-interacting cold-atoms quasicondensates~\cite{stringari2016bose,Blakie2008}. In particular, the emergent ballistic scale in two-point functions has been recently observed in photonic platforms~\cite{Charnay2026}. Establishing the practicality of observing diffusive effects in realistic experimental scenarios is a compelling question.

This work focuses on determining the two-time charge-charge correlations $\langle {\rm q}_n(t,x) {\rm q}_m(0,0)\rangle_c\equiv \langle {\rm q}_n(t,x) {\rm q}_m(0,0)\rangle-\langle {\rm q}_n(t,x) \rangle\langle{\rm q}_m(0,0)\rangle$ in the defocusing (or repulsive) NLS equation up to the diffusive scale, and their numerical validation with Monte-Carlo numerical data. As a byproduct, we show that correlation functions up to the diffusive scale are indeed fully determined by hydrodynamics, while non-hydrodynamic processes affect faster scales. Importantly, numerical simulations allow us to quantify the importance of beyond-diffusive corrections and determine the realistic timescales needed to observe diffusion, and compare it with realistic experimental regimes. It is worth remarking that while expressions for the diffusion constants are provided in full generality for integrable models in terms of the quasiparticle spectrum and their scattering properties~\cite{DeNardis2018}, this is not naively translated to the NLS due to the singular scattering shift~\cite{DelVecchio2020,Koch2022}. To retrieve a properly regularized, and thus finite, expression we look at the NLS equation as the classical limit of the quantum Lieb-Liniger model, an approach that has been successfully applied to a variety of cases~\cite{DelVecchio2020,Koch2022,Bastianello2018,Koch2023,Bastianello2024}.

This work is organized as follows. In Section~\ref{sec_hydro_corr}, we overview the rudiments of integrable models and GHD, and apply it to determine diffusive corrections to the ballistic scaling of charge-charge correlation functions.
In Section~\ref{sec_diff_NLS}, we turn to the NLS equation by first establishing the connection with the quantum Lieb-Liniger model, and obtaining the sought regularized expression for correlation functions up to the diffusive scale. Finally, before concluding, Section~\ref{sec_numerics} compares analytical predictions with high-precision numerical data.

\section{Integrable systems at the hydrodynamic scale: Generalized Hydrodynamics and correlation functions}
\label{sec_hydro_corr}

In this Section we introduce the fundamental concepts of integrability and GHD for generic models, see also Refs.~\cite{takahashi2005,Bastianello2022,Doyon2025} for reviews on the topic. Later, we use these techniques to derive predictions for charge-charge correlations up to the diffusive scale.

\subsection{Overview of integrability and generalized hydrodynamics}

Integrable systems feature infinitely-many commuting conserved charges ${\rm Q}_j=\int \dd x \, {\rm q}_j(x)$, among which we find the Hamiltonian. Generalized equilibrium states, i.e. homogeneous stationary states satisfying fundamental extensivity requirements, are GGEs with measure $\frac{1}{\mathcal{Z}}\exp\left(-\sum_j \beta_j {\rm Q}_j\right)$, with $\beta_j$ suitable Lagrange multipliers to tune the expectation value of the charges $\langle {\rm Q}_j\rangle$. Albeit appealing from the thermodynamic point of view, this representation of GGEs can be rather inconvenient due to the complicated form of conservation laws as function of microscopic degrees of freedom.
An alternative representation is provided by the density of states of the underlying quasiparticles excitations, also called root density in quantum integrable models. Quasiparticles are labeled by a continuous real quantum number $\lambda$ called \emph{rapidity}, and possibly by an additional internal quantum number denoting the species of the excitation. For simplicity, we consider cases with only one quasiparticle species, but generalizations are straightforward.

In GGEs, the expectation values of the charges and root density $\rho(\lambda)$ are linearly related
\be\label{eq_ch_root}
\langle {\rm q}_j\rangle=\int \dd\lambda\, h_j(\lambda)\rho(\lambda)\, , 
\ee
where $h_j(\lambda)$ are state-independent functions called charge eigenvalues that depend on the model. The charges' expectation value fully determines both the root density and the Lagrange multipliers: the two are directly related in the framework of thermodynamic Bethe ansatz through non-linear integral equations~\cite{takahashi2005} (see also Ref.\cite{Bastianello2024}) 
\be\label{eq_TBA}
s'[\vartheta(\lambda)]=\sum_j \beta_j h_j(\lambda)+\int \dd\lambda' \mathcal{T}(\lambda-\lambda')\{\vartheta(\lambda') s'[\vartheta(\lambda')]-s[\vartheta(\lambda')]\}\,.
\ee
Above, $\mathcal{T}(\lambda)$ is the scattering kernel and it encodes the scattering shift experienced by two colliding particles. More precisely, the scattering shift of a tracer with rapidity $\lambda$ colliding with another one of rapidity $\lambda'$ is $-\frac{2\pi}{\partial_\lambda p(\lambda)}\mathcal{T}(\lambda-\lambda')$, with $p(\lambda)$ the quasiparticle momentum.
The function $s[\vartheta]$, with $s'[\vartheta]$ being its derivative with respect to the argument, is the entropy contribution of each mode. In quantum models the entropy is of Fermi-Dirac type $s_\text{FD}[\vartheta]=-\vartheta \log\vartheta-(1-\vartheta)\log(1-\vartheta)$~\cite{takahashi2005}, whereas in classical PDEs, radiative $s_\text{Rad}[\vartheta]=\log\vartheta$ and solitonic $s_\text{Sol}=\vartheta-\vartheta\log\vartheta$ emerge, with possibly non-trivial additional deformations~\cite{Koch2022,Koch2023,Bastianello2024}. We anticipate that the entropy in the Lieb-Liniger model is of Fermi-Dirac type, whereas in the defocusing NLS a conventional radiative mode is found~\cite{DelVecchio2020,Koch2022}.
The filling function, or occupancy, $\vartheta(\lambda)=\rho(\lambda)/\rho^t(\lambda)$ represents the density of states normalized to the allowed phase-space density $\rho^t(\lambda)=\frac{\partial_\lambda p(\lambda)}{2\pi}\left[1+\frac{2\pi}{\partial_\lambda p(\lambda)}\int \dd\lambda' \mathcal{T}(\lambda-\lambda')\rho(\lambda')\right]$. Due to the connection between $\mathcal{T}$ and the scattering shift, it is manifest that $\rho^t$ captures the renormalization of the bare available phase space density $\partial_\lambda p(\lambda)/(2\pi)$ to an effective relative volume where the cumulative scattering shift experienced by the tracer particle has been removed.
It is very useful to introduce a separated notation for the so-called \emph{dressing operation}. For any test function $\tau(\lambda)$ we define the dressing operator $\tau(\lambda)\to \tau^\dr(\lambda)$ as the solution of the linear integral equation
\be\label{eq_dr}
\tau^{\dr}(\lambda) = \tau(\lambda)+ \int \dd \lambda' \mathcal{T}(\lambda-\lambda')\vartheta(\lambda') \tau^{\dr}(\lambda')\, .
\ee
The dressing operation ubiquitously appears when handling the thermodynamics and hydrodynamics of integrable models. It is worth noticing that $\rho^t(\lambda)=\frac{1}{2\pi}(\partial_\lambda p(\lambda))^\dr$.

Thermodynamics concerns homogeneous and stationary systems, but it also provides the pillars on which hydrodynamics is built. One considers weak modulations in space and time, in such a way that locally the system is approximately described by a GGE: the root density thus gets promoted to a space-time dependent function $\rho(\lambda)\to \rho(\lambda,t,x)$ locally describing the state within each fluid cell. GHD is formulated as an appropriate kinetic equation for the phase space density, or equivalently and often more conveniently, the filling function $\vartheta(\lambda,t,x)$.

In their more fundamental form, describing the propagation of inhomogeneous states on an otherwise homogeneous background and at the Euler scale $t\sim x$, the GHD equation reads~\cite{Alvaredo2016,Bertini2016}
\be\label{eq_Euler_GHD}
\partial_t \vartheta(\lambda)+v^\eff(\lambda)\partial_x\vartheta(\lambda)=0\, ,
\ee
where we suppress the space-time dependence of the filling fraction to ease the notation, and introduce the effective velocity $v^\eff(\lambda)\equiv (\partial_\lambda \epsilon(\lambda))^\dr/(\partial_\lambda p(\lambda))^\dr$, where $\epsilon(\lambda)$ is the quasiparticle energy. We notice that the effective velocity implicitly depends on the state itself through the dressing equations, and thus Eq.~\eqref{eq_Euler_GHD} is a highly non-linear equation.
Euler GHD~\eqref{eq_Euler_GHD} does not suffice for our scope, as we aim to go beyond and introduce the diffusive scale.

As outlined in the introduction, a complete description of the diffusive scale quickly becomes rather complicated. Diffusive corrections generated from inhomogeneous states require not only the determination the root density itself, but of its two-point functions as well~\cite{Hubner2025}: this approach consistently predicts the evolution of one and two-point correlators. In the regime where small fluctuations are propagated on an otherwise uniform background, recent results~\cite{krajnik2026} showed the diffusive scale is not captured by Edwards-Wilkinson type of diffusion, but rather different stochastic equations describing convective diffusion~\cite{Medenjak2020}. 

However, as far as one is interested in two-point functions only, whose computation requires to propagate small fluctuations through linearized GHD equation, the  simplified equation from the work on diffusion in integrable models~\cite{DeNardis2018} can be used
\begin{equation}\label{eq_diff_GHD}
    \partial_t \delta \vartheta(\lambda) + v^{\rm eff}(\lambda) \partial_x \delta \vartheta(\lambda) = \frac{1}{2}\int \dd\lambda' \tilde{\mathfrak{D}}(\lambda,\lambda') \partial_x^2 \delta \vartheta(\lambda')\, ,
\end{equation}
where $\delta \vartheta (\lambda)$ denotes a small perturbation on top of the homogenoeus GGE, which fixes both $\veff(\lambda)$ and the diffusion operator $\tilde{\mathfrak{D}}(\lambda,\lambda')$.
From the microscopic standpoint, diffusion can be linked to the Onsager matrix by integrating the current-current autocorrelation function over space and time. The correlation function itself can be then determined with the help of the spectral decomposition and the thermodynamic form-factors~\cite{DeNardis2018}.

Alternatively, a clear physical insight is provided by purely hydrodynamic arguments, through the ``diffusion from convection" mechanism~\cite{Gopalakrishnan2019,Medenjak2020}. In this framework, the Euler-scale GHD equation is promoted to be the hydrodynamic equation governing the propagation of typical fluctuations, and not only the average background. Hence, the effective velocity inherits the fluctuations from the background and it can be expanded as
\be
v^\text{fluct}(\lambda)=v^\eff(\lambda)+\int\dd\lambda' g(\lambda,\lambda')\phi(\lambda')\, ,
\ee
where $\phi(\lambda)$ is a convenient normal-mode reparametrization of the fluctuations of the density of state $\delta\rho(\lambda)$ as
$
\rho^t(\lambda)\phi(\lambda)=\delta \rho(\lambda)-\vartheta(\lambda)\int \dd\lambda'\mathcal{T}(\lambda-\lambda')\delta\rho(\lambda')$. The $g(\lambda,\lambda')$ operator can be computed from a direct expansion of the definition of $v^\eff$ and it reads~\cite{Medenjak2020}
\be\label{eq_gtensor}
g(\lambda,\lambda')=\mathcal{T}^\dr(\lambda,\lambda')\sqrt{\rho(\lambda')f(\lambda')}\frac{v^\eff(\lambda)-v^\eff(\lambda')}{2\rho^t(\lambda)}\, ,
\ee
where the scattering shift is dressed with respect to the left coordinate, and $f(\lambda)$ is the statistical factor $f(\lambda)\equiv -1/(\vartheta(\lambda)s''[\vartheta(\lambda)])$.
The operator $g(\lambda,\lambda')$ determines the diffusion matrix as

\be\label{eq:diff_operator}
\frac{1}{2}\tilde{\mathfrak{D}}(\lambda,\lambda') = \delta(\lambda-\lambda') \tilde{w}(\lambda') - \tilde{W}(\lambda,\lambda'), \ee
where $\tilde{w}(\lambda)=\int \dd \lambda' \left[\frac{\rhot(\lambda')}{\rhot(\lambda)}\right]^2 \tilde{W}(\lambda',\lambda)$ and 
\be\label{eq_W}
\tilde{W}(\lambda,\lambda')\equiv -2\frac{\rho^t(\lambda')}{\rho^t(\lambda)} \sqrt{\frac{\rho(\lambda)f(\lambda)}{\rho(\lambda')f(\lambda')}}\frac{ g(\lambda,\lambda')g(\lambda',\lambda)}{|v^\eff(\lambda)-v^\eff(\lambda')|}= \frac{1}{2}\left(\frac{ \mathcal{T}^{\rm dr}(\lambda,\lambda')}{\rhot(\lambda)}\right)^2 \rho(\lambda) f(\lambda)|v^{\rm eff}(\lambda)-v^{\rm eff}(\lambda')|\, ,
\ee

We anticipate that in the NLS equation, in contrast with Lieb-Liniger and other quantum integrable models, $\mathcal{T}^\dr(\lambda,\lambda')$ develops a Dirac delta singularity for coincident rapidities. This singularity, however, becomes trivial in the $g(\lambda,\lambda')$ tensor, which vanishes at coincident rapidities due to the relative velocity appearing in Eq.~\eqref{eq_gtensor}. This provides the correct regularization procedure for Eq.~\eqref{eq_W} where, otherwise, an undefined $[\delta(\lambda-\lambda')]^2$ term would appear. Interestingly, by looking at the diffusion matrix in NLS as the classical limit of Lieb-Liniger, the regularized version of $\mathcal{T}^\dr$, from which the $\delta-$singularity is subtracted, naturally appears in the expressions.

\subsection{Two-point correlation functions at the diffusive scale}

From the knowledge of thermodynamic potentials encoded in the TBA equation~\eqref{eq_TBA}, it is straightforward to obtain the susceptibility matrix, i.e. the integrated equal-time two point function $C_{n,m}\equiv \int \dd x\langle {\rm q}_n(x){\rm q}_m(0)\rangle_\text{c}$, through standard thermodynamic identities $C_{n,m}=-\partial_{\beta_n}\langle {\rm q}_m(x)\rangle$. Combining Eq.~\eqref{eq_ch_root} and Eq.~\eqref{eq_TBA}, it follows $ C_{n,m} = \int \dd \lambda \,\rho(\lambda) f(\lambda) h_n^\dr(\lambda) h_m^\dr(\lambda)$. With the advent of GHD, this identity can be lifted from statics to dynamics by focusing on the structure factor $S_{n,m}(t,x)\equiv \langle {\rm q}_n(t,x) {\rm q}_m(0,0)\rangle_\text{c}$.

From the late-time behavior of the structure factor, one can define other fundamental transport coefficients, such as the Drude weight $D_{n,m}$ governing the Euler (or ballistic) scale, and the Onsager matrix $\mathfrak{L}_{n,m}$ describing diffusive scales~\cite{DeNardis2022,DeNardis2019}
\be
    \frac{1}{2} \int \dd x\,  x^2 \left[S_{n,m}(t,x) + S_{n,m}(-t,x)\right] =D_{n,m}t^2+\mathfrak{L}_{n,m}t +O(t^0)
\ee

where the Drude weight is also computable as
$   D_{n,m}=\lim_{t \to \infty} \frac{1}{2t} \int _{-t}^t \dd \tau \int \dd x \langle {\rm j}_n(\tau,x) {\rm j}_m(0,0) \rangle_\text{c}$, whereas the Onsager matrix is $\mathfrak{L}_{n,m} = \lim_{t \to \infty} \int_{-t}^t \dd \tau \left[ \int \dd x \langle {\rm j}_n(\tau,x) {\rm j}_m(0,0)\rangle_c -D_{n,m} \right]$.
GHD provides quantitative predictions for the Drude weight~\cite{Doyon2017,Doyon2018} and Onsager matrix~\cite{DeNardis2018}, valid for general integrable models. Here, we wish to primarily focus on finer details of the structure factor.

On the general basis, the correlation function of the hydrodynamic modes is expected to be of the form
\be\label{eq_diff}
S_{n,m}(t,t\zeta)=\frac{1}{t} \left[S_{n,m}^\text{E}(\zeta)+\frac{1}{t} S^\text{D}_{n,m}(\zeta)+\frac{1}{t^{\alpha-1}}S^{(\alpha)}_{n,m}(\zeta)+...\right],
\ee
where $S_{n,m}^\text{E}(\zeta)$ and $S^\text{D}_{n,m}(\zeta)$ are the Euler and diffusive scale correlations respectively, and $S^{(\alpha)}_{n,m}(\zeta)$ describes the next subleading scales. In the Linear-Schr\"odinger equation, i.e. the non-interacting limit of the model of interest and analogously to the case of free bosons, $S_{n,m}(\zeta)$ can be naively computed through the Green function and Wick theorem, leading to a non-vanishing Euler scale contribution, a zero diffusive term $S^\text{D}_{n,m}(\zeta)=0$, and fixing the next leading exponent $\alpha=3$. In particular, $S^{(\alpha)}_{n,m}(\zeta)$ is associated to next-to-leading order in a saddle point approximation of the Green function, and are thus non-hydrodynamic effects. Aside from the non-interacting limit, we can use GHD to study the correlation function, which up to the diffusive scale reads~\cite{DeNardis2022}
\be\label{eq_S_diffghd}
S_{n,m}(t,t\zeta)=\int \frac{\dd k}{2\pi} e^{ik \zeta t} \int \dd\lambda\dd\lambda'\,  \exp\left[-(i v^\eff\mathbb{1}+\frac{1}{2}k\tilde{\mathfrak{D}})kt\right]_{\lambda,\lambda'} \mathfrak{S}_{n,m}(\lambda,\lambda')+\mathcal{O}(t^{-3})\, .
\ee
Above, we conveniently defined the susceptibility matrix in the quasiparticle basis
\be
\mathfrak{S}_{n,m}(\lambda,\lambda')=h^\dr_n(\lambda)\rho^t(\lambda)h^\dr_m(\lambda')\vartheta(\lambda') f(\lambda')\, .
\ee
In Appendix~\ref{app:correlations} we revise the derivation of Eq.~\eqref{eq_S_diffghd} from the linear response theory. 
Reaching the sought expression for the diffusive contribution $S^\text{D}_{n,m}(\zeta)$ requires extracting the asymptotics from the integral expression for $S_{n,m}(t,t\zeta)$. At Euler scales, where $x$ and $t$ are sent to infinity with their ratio fixed $\zeta=x/t$ and thus
$\lim_{t\to \infty} t S_{n,m}(t,\zeta t)\Big|_{\zeta =\text{const.}}=S^\text{E}_{n,m}(\zeta)$, the diffusion operator can be neglected and the exponential term in~\eqref{eq_S_diffghd} becomes a diagonal operator. This yields
\be\label{eq_ball}
S^\text{E}_{n,m}(\zeta)=\int \dd\lambda\,  \delta( v^\eff(\lambda)-\zeta)\rho(\lambda)f(\lambda)h^\dr_n(\lambda)h^\dr_m(\lambda).
\ee

To capture the diffusive scale, we need to understand the non-diagonal action of the exponential operator.
To this end we define the operator $\mathcal{M}(k)$ in the rapidity space, which parametrically depends on $k$, with matrix elements $\mathcal{M}_{\lambda,\lambda'}(k)=i \delta(\lambda-\lambda')v^\eff(\lambda)+\frac{1}{2}k \tilde{\mathfrak{D}}(\lambda,\lambda')$: for large times $t$, the integral in Eq.~\eqref{eq_S_diffghd} mainly receives contributions from small Fourier modes $k$. Therefore, we analyze the eigenvectors of $\mathcal{M}$ in perturbation theory, treating $k\tilde{\mathfrak{D}}$ as a small perturbation. 

At zeroth order, the operator is trivially diagonalized with eigenvectors $u_0(\lambda,\alpha)= \delta(\lambda-\alpha)$ with eigenvalues with label $\alpha$ given by $\Lambda_0(\alpha) = i \veff(\alpha)$, and the pure Euler result~\eqref{eq_ball} is immediately retrieved.
We now go one order beyond. Since $\tilde{\mathfrak{D}}$ is not symmetric, left and right eigenvectors should be handled separately: the right eigenvector is expanded as $u(\lambda,\alpha)=u_0(\lambda,\alpha)+k \Delta u(\lambda,\alpha) + O(k^2)$, while the left is  $\bar{u}(\lambda,\alpha)=u_0(\lambda,\alpha)+k \Delta \bar{u}(\lambda,\alpha) + O(k^2)$.
We impose the right eigenvalue equation

\be
\int \dd \lambda'\, \mathcal M_{\lambda,\lambda'}\big[u_0(\lambda',\alpha)+k\,\Delta u(\lambda',\alpha)\big]
= \big[\Lambda(\alpha)+k\,\Delta\Lambda(\alpha)\big]\big[u_0(\lambda,\alpha)+k\,\Delta u(\lambda,\alpha)\big]\, ,
\ee
where we expanded the eigenvalue as $\Lambda(\alpha) = \Lambda_0(\alpha) + k \Delta \Lambda(\alpha) +O(k^2)$. Solving the above equation up to the first order in $k$, we find
\begin{equation}\label{eq_Du}
\Delta u(\lambda,\alpha) = -i\frac{\Delta\Lambda(\alpha)\delta(\lambda-\alpha) - \tilde{w}(\alpha)\delta(\lambda-\alpha) + \tilde{W}(\lambda,\alpha)}
{v^\eff(\lambda)-v^\eff(\alpha)}.
\end{equation}
The shift in the eigenvalue $\Delta \Lambda(\alpha)$, which is yet to be fixed, can be self-consistently determined by choosing it to prevent the singularity in Eq.~\eqref{eq_Du} for $\lambda\to \alpha$, hence $\Delta \Lambda(\alpha)=\tilde{w}(\alpha)$. A similar analysis can be performed for the left eigenvalues, leading to 
\be
\Delta u(\lambda,\alpha) =-i \dfrac{\tilde{W}(\lambda,\alpha)}{v^\eff(\lambda)-v^\eff(\alpha)}, \qquad \Delta \bar{u}(\lambda,\alpha) = -i\dfrac{\tilde{W}(\alpha,\lambda)}{v^\eff(\lambda)-v^\eff(\alpha)}.
\ee
Hence, we have $[e^{-\mathcal{M} kt}]_{\lambda,\lambda'}\simeq \int \dd \alpha\,  e^{-ik\veff(\alpha)t-k^2 \tilde{w}(\alpha)t}
     [\delta(\lambda-\alpha)+ k \Delta u(\lambda,\alpha)][\delta(\lambda'-\alpha) +k \Delta \bar{u}(\lambda',\alpha)]$. By expanding the product of left and right eigenvectors discarding $\mathcal{O}(k^2)$ contribution and plugging it in Eq.~\eqref{eq_S_diffghd}, we reach two terms $S_{n,m}(t,t\zeta)=A_{n,m}(t,t\zeta)+B_{n,m}(t,t\zeta)+\mathcal{O}(t^{-3})$ that is convenient to handle separately.

     \be
A_{n,m}(t,t\zeta)=\int \frac{\dd k}{2\pi} \int \dd\lambda\,  e^{ik \zeta t-i k v^\eff(\lambda) t-k^2\tilde{w}(\lambda)t}  \mathfrak{S}_{n,m}(\lambda,\lambda)\, ,
     \ee

 \begin{multline}
B_{n,m}(t,t\zeta)=\int \frac{\dd k}{2\pi}  \int \dd\lambda\dd\lambda'\, \left[ e^{ik \zeta t-i k v^\eff(\lambda') t-k^2\tilde{w}(\lambda')t} k\Delta u(\lambda,\lambda')
+  e^{ik \zeta t-i k v^\eff(\lambda) t-k^2\tilde{w}(\lambda)t} k \Delta \bar{u}(\lambda',\lambda)\right]
\mathfrak{S}_{n,m}(\lambda,\lambda')\, .
\end{multline}

In the term $A_{n,m}$, the gaussian integral in $k$ can be performed exactly and subsequently expanded for large $t$, obtaining
\be
A_{n,m}(t,t\zeta)=\frac{1}{t} \int \dd\lambda \delta (\zeta-v^\eff(\lambda)) \mathfrak{S}_{n,m}(\lambda,\lambda)+\frac{1}{t^2}\partial^2_\zeta\int \dd\lambda \delta(\zeta-v^\eff(\lambda))\tilde{w}(\lambda)\mathfrak{S}_{n,m}(\lambda,\lambda)+\mathcal{O}(t^{-3})\,.
\ee
Notice that the first term above is exactly the Euler contribution Eq.~\eqref{eq_ball}.
In the term $B_{n,m}$, the eigenvalue correction in the exponential can be disregarded entirely, and we obtain the derivative of a Dirac delta. 

\be
B_{n,m}(t,t\zeta)=-\frac{1}{t^2}i\partial_\zeta  \int \dd\lambda\dd\lambda'\, \left[ \delta(\zeta-v^\eff(\lambda'))\Delta u(\lambda,\lambda')
+  \delta(\zeta-v^\eff(\lambda)) \Delta \bar{u}(\lambda',\lambda)\right]
\mathfrak{S}_{n,m}(\lambda,\lambda')+\mathcal{O}(t^{-3})\, .
\ee

To summarize, we finally reach the following expression for the diffusive contribution of the structure factor

\be\label{eq:diff_correction}
S^{\rm D}_{n,m}(\zeta)=\int \dd\lambda \dd\lambda'\,\Big\{\delta''(\zeta-v^\eff(\lambda))\delta(\lambda-\lambda')\tilde{w}(\lambda)   -i\left[ \delta'(\zeta-v^\eff(\lambda'))\Delta u(\lambda,\lambda')
+  \delta'(\zeta-v^\eff(\lambda)) \Delta \bar{u}(\lambda',\lambda)\right]\Big\}
\mathfrak{S}_{n,m}(\lambda,\lambda')\, ,
\ee
where $\delta'$ and $\delta''$ denotes the first and second derivative of the Dirac delta with respect to its argument. Notice that the expression above is real because $\Delta u$ and $\Delta \bar{u}$ are purely imaginary.
Let us note that the found formula for beyond Euler correlations, once specialized to the Lieb-Liniger model and for the density-density correlator, agrees with the exact strong-coupling expansion from Ref.~\cite{Granet2021}, see Appendix~\ref{app:LLlargec} for details.

\section{The NonLinear Schr\"odinger equation}
\label{sec_diff_NLS}

After providing a general overview of fundamental concepts of integrability, and obtaining the diffusive corrections to the structure factor, we specialize these results to the model of interest for us, namely the NLS equation.
The NLS equation $i\partial_t\psi=-\partial_x^2\psi+2c |\psi|^2\psi$ for the complex field $\psi(t,x)$ can be retrieved from the Hamiltonian
\be\label{eq_nls_H}
H=\int \dd x\, |\partial_x\psi|^2+c |\psi|^4\, 
\ee
by using the canonical Poisson brackets $\{\psi(t,x),\psi^*(t,y)\}=i\delta(x-y)$. The model is integrable for arbitrary values of the interaction strength $c$, but hereafter we focus on the repulsive phase only $c>0$. Notable conserved quantities, besides the Hamiltonian, are the density $\varrho(t,x)=|\psi(t,x)|^2$ and the momentum $p(t,x)=\Im[\psi^* \partial_x\psi]$ which, due to Galilean invariance, it is also the density current. From the viewpoint of GHD, the NLS spectrum encompasses a single radiative mode with entropy $s[\vartheta(\lambda)]=\log\vartheta$,
the rapidity $\lambda$ spans the whole real axis, and the charge eigenvalues associated to the density, momentum and energy are respectively $1$, $\lambda$ and $\lambda^2$.

The scattering kernel is singular and it reads $\mathcal{T}(\lambda-\lambda')=-\frac{1}{2\pi}\partial_\lambda\frac{2c}{\lambda-\lambda'}$~\cite{DelVecchio2020}: the singularity must be properly regularized under the sign of integrals through the principal-value regularization. With this regularization, the thermodynamic integral equations~\eqref{eq_TBA} and the dressing equations~\eqref{eq_dr} applied to smooth bare functions, are finite. Hence, the predictions for the structure factor at Euler scale~\eqref{eq_ball} can be immediately applied to the NLS case.

The situation becomes more intricate regarding diffusion, as the dressing of the scattering kernel needs to be properly regularized.
To circumvent this problem and find the proper regularization, it is useful to look at the NLS equation as the classical limit of its quantum relative, the Lieb-Liniger model~\cite{DelVecchio2020,Koch2022}. The normal-ordered Lieb-Liniger Hamiltonian is formally identical to the NLS one~\eqref{eq_nls_H}, provided that classical fields are replaced by quantum operators $\psi(t,x)\to \hat{\psi}_{q}(t,x)$ and $\psi^*(t,x)\to \hat{\psi}^\dagger_{q}(t,x)$, satisfying canonical bosonic commutation relations $[\hat{\psi}_\q(t,x),\hat{\psi}^\dagger_\q(t,y)]=\delta(x-y)$, and we use $c_\q$ to denote the quantum interaction.
The spectrum of the Lieb-Liniger model comprises a single mode with rapidity $\lambda$ with Fermi-Dirac statistics, the charge eigenvalues are identical to the NLS equation, whereas the scattering kernel reads $\mathcal{T}_\q(\lambda)=\frac{1}{\pi}c_q(c_q^2+\lambda^2)^{-1}$, which is regular and it allows for a direct computation of the formulas outlined in the previous section.

The NLS equation well approximates the Lieb-Liniger model in the semiclassical limit, obtained in the limit of large mode occupation numbers and weak interactions. Hence, the strategy is to take such a limit at the level of GHD to find the regularized diffusion operator.
It is convenient to introduce a fictitious Planck constant $\hbar\to 0$. At the level of Hamiltonian and correlation functions, the semiclassical scaling is retrieved through the scaling $c_\q\sim \hbar c$ and $\hat{\psi}_\q(t,x)\sim \hbar^{-1/2}\psi(t,x)$ where, at the level of fields, the correspondence holds in a weak sense in correlation functions.

For what it concerns thermodynamics, the correspondence reads (we use the label ``$\q$" when referring to quantum objects)
\be\label{eq_cl_recap}
\rho_\q(\lambda)\simeq \frac{1}{\hbar}\rho(\lambda)\, ,\hspace{2pc} \rho^t_\q(\lambda)-\rho_\q(\lambda)\simeq \rho^t(\lambda)\, , \hspace{2pc} \tau^\dr_\q(\lambda)\simeq \hbar^{-1}\vartheta(\lambda) \tau^\dr(\lambda)\, .
\ee
where the correspondence holds at the leading order in $\hbar$. Using the above correspondence, it is straightforward to obtain the Euler-scale structure factor~\eqref{eq_ball} for the NLS equation from the corresponding object in the Lieb-Liniger model.

We now proceed to analyze the diffusive scale. 
We start from the linearized diffusive equations~\eqref{eq_diff_GHD}: using  $\vartheta_q(\lambda)\simeq 1-\hbar/\vartheta(\lambda)$ and taking from this reaching the correspondence for small variations $\delta \vartheta_q(\lambda)\simeq \frac{\hbar}{[\vartheta(\lambda)]^2}\delta \vartheta(\lambda)$, the quantum diffusive equation~\eqref{eq_diff_GHD} becomes, at the leading order in $\hbar$, equivalent to $\partial_t \delta \vartheta(\lambda) + v^{\rm eff}(\lambda) \partial_x \delta \vartheta(\lambda) = \frac{1}{2}\int \dd\lambda' \lim_{\hbar\to 0}\left\{\tilde{\mathfrak{D}}_\q(\lambda,\lambda')\left[\frac{\vartheta(\lambda)}{\vartheta(\lambda')}\right]^2\right\} \partial_x^2 \delta \vartheta(\lambda')$.
We thus establish the correspondence 
\be
\tilde{\mathfrak{D}}(\lambda,\lambda')=\lim_{\hbar\to 0}\left\{\tilde{\mathfrak{D}}_\q(\lambda,\lambda')\left[\frac{\vartheta(\lambda)}{\vartheta(\lambda')}\right]^2\right\}\, .
\ee
Using the correspondence Eq.~\eqref{eq_cl_recap} in the above limit, the classical diffusion operator can be brought in the general form~\eqref{eq:diff_operator}, provided the classical $\tilde{W}(\lambda,\lambda')$ corresponds to $
\tilde{W}(\lambda,\lambda')\equiv \frac{1}{2} \left(\frac{\lim_{\hbar\to 0}\left\{\hbar \vartheta^{-1}(\lambda)\mathcal{T}_\q^\dr(\lambda,\lambda')\right\}}{\rhot(\lambda) \vartheta(\lambda') }\right)^2 \rho(\lambda) f(\lambda)|\veff(\lambda) -\veff(\lambda')|$.
The last step consists in taking the classical limit of the quantum dressed scattering kernel.
We conveniently split the quantum kernel as $\mathcal{T}_\q(\lambda)=\delta(\lambda)+\hbar \tilde{\mathcal{T}}(\lambda)$, where $\tilde{\mathcal{T}}(\lambda)$ is such that $\lim_{\hbar\to 0}\tilde{\mathcal{T}}(\lambda)=\mathcal{T}(\lambda)$ under the integral sign. More broadly, this limit can be taken as the properly regularized definition of the classical scattering kernel.  
We first rewrite the dressing equation for the quantum scattering kernel exactly as
\be
[1-\vartheta_\q(\lambda) ]\mathcal{T}^\dr_\q(\lambda,\lambda')=\delta(\lambda-\lambda')+ \hbar \tilde{\mathcal{T}}(\lambda-\lambda') + \hbar\int \dd \lambda''  \tilde{\mathcal{T}}(\lambda-\lambda'') \vartheta_\q(\lambda'') \mathcal{T}^\dr_\q(\lambda'',\lambda'),
\ee
and, at the leading order in $\hbar$, we establish $
    \frac{\hbar}{\vartheta(\lambda)}\mathcal{T}^\dr_\q(\lambda,\lambda') \to \delta^\dr(\lambda,\lambda')$
where $\delta^\dr(\lambda,\lambda')$ is the classical dressing of the Dirac $\delta$ function.

Finally, from the classical dressing equations, we can write the identity  $\delta^\dr(\lambda,\lambda')=\delta(\lambda-\lambda')+\mathcal{T}^\dr(\lambda,\lambda')\vartheta(\lambda')$, where all quantities concern the classical NLS equation.
As we have already anticipated, we have the freedom to add or subtract Dirac $\delta$s contribution to $\mathcal{T}^\dr$, since these terms do not contribute in the diffusion matrix, as it is clear at the level of $g(\lambda,\lambda')$ operators~\eqref{eq_gtensor}.
Therefore, we find the $\tilde{W}(\lambda,\lambda')$ operator in the classical NLS
\be\label{eq_cl_W}
\tilde{W}(\lambda,\lambda')\equiv \frac{1}{2} \left(\frac{\mathcal{T}^\dr(\lambda,\lambda')}{\rhot(\lambda)  }\right)^2 \rho(\lambda) f(\lambda)|\veff(\lambda) -\veff(\lambda')|\, ,
\ee
which, as expected, is consistent with the general form of diffusion for integrable systems.
Above, the convention to regularize singular contributions to $\mathcal{T}^\dr(\lambda,\lambda')$ in the form $\sim \delta(\lambda-\lambda')$ simply by discarding them, if present, should be adopted.
Interestingly, $\mathcal{T}^\dr(\lambda,\lambda')$ has such singularities, whereas there are no Dirac-$\delta$ singularities in the natural byproduct of the classical limit $\delta^\dr(\lambda,\lambda')$, where only  mild (i.e. logarithmic) singularities remain. Hence, for practical numerical purposes, working with $\delta^\dr(\lambda,\lambda')$ should be preferred compared to a direct inspection of the dressed scattering kernel, see Appendix~\ref{app_GHD}.

To understand the singular behavior of $\delta^\dr(\lambda,\lambda')$, and thus of the dressed scattering kernel, we begin by splitting $\delta^\dr(\lambda,\lambda')$ in a singular and regular part $\delta^\dr(\lambda,\lambda')=\delta^\dr_{\rm reg}(\lambda,\lambda')+\delta^\dr_{\rm sing}(\lambda,\lambda')$, where we define the singular part as the solution of the following equation
\be\label{eq:delta_sing}
\delta^\dr_{\rm sing}(\lambda,\lambda') = \delta(\lambda-\lambda')+ \vartheta(\lambda') \int \dd \lambda'' \mathcal{T}(\lambda-\lambda'') \delta^\dr_{\rm sing}(\lambda'',\lambda')\, .
\ee
Therefore, the remaining term $\delta^\dr_\text{reg}(\lambda,\lambda')$ must satisfy
\begin{equation}\label{eq:delta_reg}
    \delta^\dr_{\rm reg}(\lambda,\lambda')=\int \dd \lambda'' \mathcal{T}(\lambda-\lambda'') (\vartheta(\lambda'') - \vartheta(\lambda') )\delta^\dr_{\rm sing}(\lambda'',\lambda')+ \int \dd \lambda'' \mathcal{T}(\lambda-\lambda'') \vartheta(\lambda'') \delta^\dr_{\rm reg}(\lambda'',\lambda')\, .
\end{equation}
Eq.~\eqref{eq:delta_sing} has the form of a simple convolution in the left coordinate of the operator $\delta^\dr_\text{sing}(\lambda,\lambda')$ and thus it is immediately solved in Fourier transform $\delta^\dr_{\rm sing}(\lambda,\lambda') = \int \frac{\dd \eta}{2\pi} e^{i\eta \lambda} \, \hat{\delta}^\dr_{\rm sing}(\eta,\lambda')$. Using the Fourier transform of the principal value $
    \int \dd \lambda\,  e^{-i \eta \lambda } \mathcal{T}(\lambda-\lambda') =-c|\eta|e^{-i \eta \lambda'} $
we find that $\hat{\delta}^\dr_{\rm sing}(\eta,\lambda') =\frac{e^{-i \eta \lambda'}}{1+c |\eta|\vartheta(\lambda')}$, and finally
\begin{equation}\label{eq_Sol_deltasing}
   \delta^\dr_{\rm sing}(\lambda,\lambda')=  \frac{1}{\pi c \vartheta(\lambda')} g(b)
\end{equation}
with $b=\frac{|\lambda-\lambda'|}{c \vartheta(\lambda')}$ and $g(b)\equiv\int_0^\infty \dd y \frac{\cos y}{y+b}$. The function $g(b)$ features a logarithmic singularity at small arguments $g(b) = -\gamma - \log b +\frac{\pi}{2} b+O(b^2 \log b)$, where $\gamma$ is the Euler-Mascheroni constant. Interestingly, the strong singularity in the source term of the integral equation~\eqref{eq:delta_sing} (i.e. the Dirac $\delta$) is mitigated to a logarithmic singularity in $\delta^\dr_\text{sing}(\lambda,\lambda')$.
Note that in Eq.~\eqref{eq:delta_reg} the logarithmic singularity carried by $\delta^\dr_\text{reg}(\lambda,\lambda')$ is regularized by the factor $\vartheta(\lambda'') - \vartheta(\lambda')$ in Eq.~\eqref{eq:delta_reg}, so that indeed $\delta^\dr_{\rm reg}$ is regular. While this equation cannot be analytically solved, it is straightforward to solve it numerically for practical purposes, see Appendix~\ref{app_GHD}.

\section{Comparison with numerics}
\label{sec_numerics}

Having determined the hydrodynamic predictions for the structure factor in NLS up to the diffusive scale, we now turn to the practical advantage of classical models: the possibility of testing hydrodynamic equations with ab-initio numerical simulations. The strategy is as follows: first, field configurations should be drawn from a GGE distribution. Secondly, such field profiles should be deterministically evolved through the PDE, and correlation functions can be computed by averaging over the initial conditions.

A natural choice for the GGE could be canonical Gibbs ensembles which would be relevant, for example, to describe cold atom experiments in the quasicondensate regime~\cite{Blakie2008}. Pursuing this choice, thermal states can be efficiently numerically probed using Metropolis-Hastings methods, see e.g. Ref.~\cite{Koch2022}.

However, thermal ensembles come with two major disadvantages: due to the ultraviolet (UV) catastrophe in classical wave equations, the average energy and momentum fluctuations are UV divergent. Hence, in this case, one would need to focus only on density-density structure factors which, in addition, have vanishing elements in the Onsager matrix. The second disadvantage is of numerical nature: since high-precision numerical data are needed to distill the diffusive contribution in the structure factor, the poor UV convergence of thermal ensembles requires choosing very small lattice steps in the numerical discretization of the NLS equation, resulting in prohibitively long simulation times.
Additionally, two-time correlation functions are notoriously difficult to directly probe in cold atoms due to destructive measurements: this limitation may be circumvented working in linear response with pump-and-probe protocols~\cite{Koch2009}, but resolution limits the possibility of observing small diffusive deviations in the structure factor.

Therefore, we drop altogether the option of considering thermal ensembles, and aim to engineer GGEs with well-behaved UV properties. The first problem to address is how to numerically probe such GGEs. A possibility could be deforming thermal states by adding additional local charges which further suppress high momenta, and then probe such an ensemble with Metropolis-Hasting as it was done in Ref.~\cite{Bastianello2018}. This strategy quickly becomes cumbersome as conserved charges beyond the Hamiltonian become increasingly complicated. Furthermore, adding a charge that scales as $\sim k^n$ in the momentum space, would only result in an algebraic decay $\lambda^{-n}$ of the filling fraction in the rapidity space.

Therefore, we finally adopt the following strategy: we generate controlled GGEs obtaining them as the stationary states emerging from the late-time evolution of an initial ensemble of random conditions. In particular, at the initial time the field $\psi$ is gaussianly distributed with zero mean, diagonal correlation in the momentum space and fully tunable momentum occupancy $n(k)$ which, for convenience, we chose as a Gaussian and hence having fast-decaying large momentum tails. 
Additionally, this protocol is routinely used in photonic platforms engineering the NLS as a controllable way to create GGE~\cite{Bastianello2026}. Interestingly, photonic experiments overcome the limitations imposed by destructive measurements in cold atoms, and provide a versatile platform to directly probe two-time correlation functions, with the recent observation of Euler-scale structure factors~\cite{Charnay2026}. Within this literature, the initial field ensemble is commonly referred to as ``partially coherent waves".
In parallel, with reference to the literature of quantum integrable models, we are performing the classical analogue of a ``quantum quench"~\cite{Calabrese2007}, where the initial state is a GGE for the non-interacting system $c=0$ and it is quenched to a finite value of interactions. 

Below, we overview in detail the quench protocol, the determination of the density of state $\rho(\lambda)$, and the relaxation timescales to reach the GGE. Then, we focus on probing the structure factor.

\subsection{The quench protocol}
The initial field configuration is $\psi(0,x)=\int \tfrac{\dd k}{\sqrt{2\pi}}\, B(k)e^{ik x}$ with $B(k)$ a Gaussian complex variable with zero mean and variance $\langle B(k) B^*(q)\rangle =n(k)\delta(k-q)$. 
In practice, numerical simulations are performed on a finite volume $L$ with periodic boundary conditions, and with a finite lattice spacing $a$, and the aforementioned ensemble is properly regularized, see Appendix~\ref{app:numerics}.
We choose the Fourier occupancy as a Gaussian 
\begin{equation}\label{eq:gaussian}
    n(k)=\frac{\sqrt{2 \pi} \varrho}{\sigma}e^{-k^2/2\sigma^2}.
\end{equation}
where $\sigma$ and $\varrho$ are parameters we are free to choose. Since $n(k)$ is fast-decaying in the momentum space, this is also reflected in the UV behavior of the density of states: indeed, conserved charges, that in the momentum space behave as $\sim k^n$ at large momenta, all have a finite expectation value. However, $n(k)$ is not equal to the density of state itself due to the non-trivial value of the interactions: analytically determining $\rho(\lambda)$ from the knowledge of the initial momentum distribution is an open problem.
\begin{figure}[t!]
    \centering
\includegraphics[width=\linewidth]{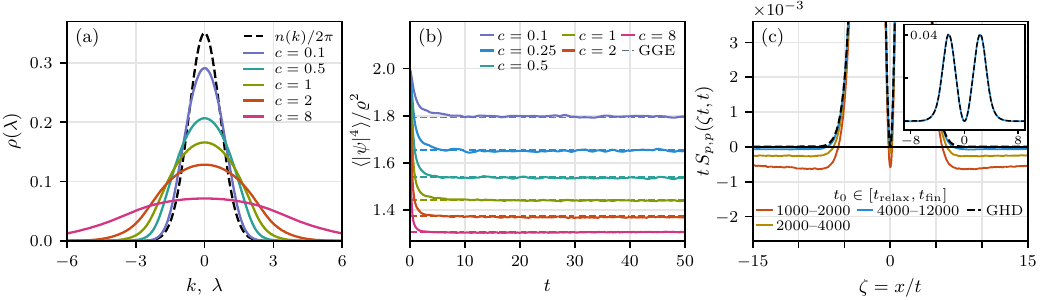}
    \caption{\textbf{Relaxation to the GGE.} We study the emergence of the GGE after a quench to finite $c$ of the initial state~\eqref{eq:gaussian} with generic parameters $\varrho=0.6$, $\sigma^2=7/15$. Details on the numerical simulations are provided in Appendix~\ref{app:numerics}. Panel $\text{(a)}$: the density of states $\rho(\lambda)$ is compared with the initial momentum distribution $n(k)$. The density of states $\rho(\lambda)$ is conserved through the dynamics in our numerical simulations, showing the discretization parameters preserve the integrability of the NLS. 
    Panel $\text{(b)}$: We show the relaxation of a representative one point function, the kurtosis. After a $c$-dependent  timescale ($t\gtrsim 10$ for the smallest considered $c$) it relaxes to the GGE plateau~\cite{DelVecchio2020} with good accuracy.
    Panel $\text{(c)}$: We consider the relaxation dynamics of two point correlation functions upon changing the relaxation time $t_{\rm relax}$. In the legend we consider different time intervals starting with $t_{\rm relax}$ and ending at $t_{\rm fin}$ from which the starting points $t_0$ are chosen. We consider $S_{p,p}(x,t ) = \langle p(t_0+t,x)p(t_0,0) \rangle_\text{c}$  with $t=10$, which for sufficiently large $t_\text{relax}$ is observed to relax with good accuracy to the Euler correlation function (dashed line). In contrast with one-point functions, in this case very large relaxation times are needed to achieve complete relaxation $t_\text{relax}\gtrsim 4000$, particularly evident in a small residual plateau at large values of $\zeta$. In inset we show the full correlator and its comparison to Euler-scale GHD prediction.
    }
\label{fig:conv}
\end{figure}
However, it can be efficiently done numerically~\cite{DelVecchio2020,Bezzaz2023,Bastianello2026}.
To this end, we need to introduce an auxiliary linear problem $\partial_x \Psi(x)=U(x)\Psi(x)$ where $\Psi(x)$ is a two dimensional vector field, and $U(x)=\sqrt{c}\Re[\psi(x)]\sigma^x+\Im[\psi(x)]\sigma^y+\frac{\lambda}{2i}\sigma^z$, with $\sigma^{x,y,z}$ the canonical Pauli matrices,  is a two by two matrix which parametrically depends on the field $\psi(x)$ and the spectral parameter $\lambda$.
It turns out that in the thermodynamic limit, the density of state can be retrieved directly propagating $\Psi(x)=\begin{pmatrix}1\\0\end{pmatrix}$ across the whole volume~\cite{Bastianello2026} 
\be\label{eq_rho_field}
\rho(\lambda)=\lim_{L\to \infty }\frac{1}{L\pi c }\log|\Psi_1(L)|\, .
\ee

Since $\rho(\lambda)$ is self-averaging and conserved through the dynamics, we can numerically determine it as follows: generate a random field configuration $\psi(0,x)$, tabulate $\rho(\lambda)$ through the above equation for several values of $\lambda$, then repeat the process averaging $\rho(\lambda)$ over several configurations. The so-determined numerical $\rho(\lambda)$ is then used as input to determine the hydrodynamic structure factor according to Section~\ref{sec_diff_NLS}, and compared with direct numerical simulations.

\begin{figure}[t!]
    \centering
\includegraphics[width=\linewidth]{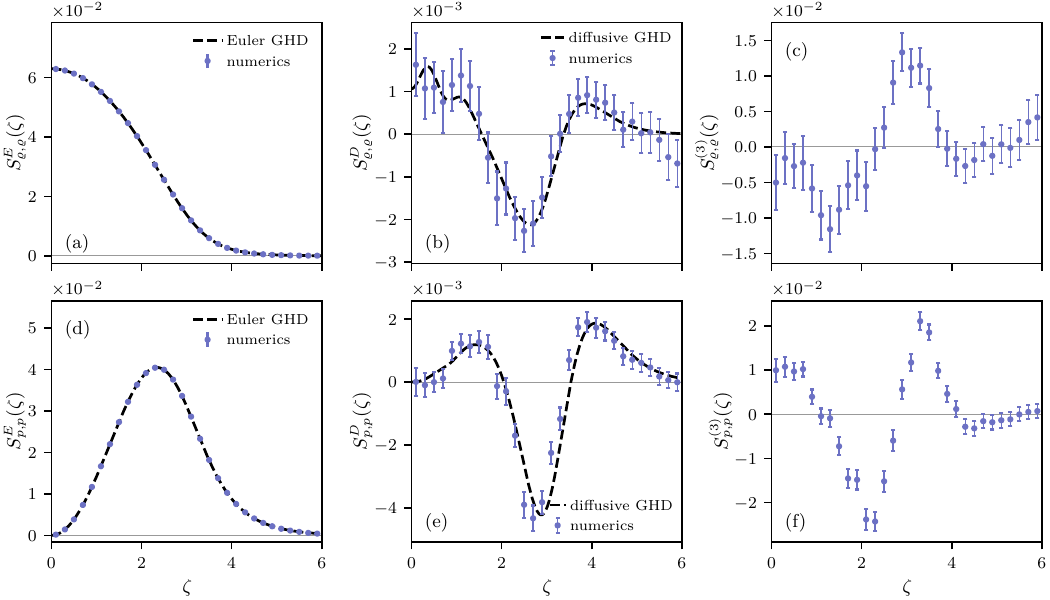}
    \caption{ \textbf{Structure factors at the Euler and diffusive scales, and beyond.}
    First row: density-density correlator, second row: momentum-momentum correlator. In panels $\text{(a)}$ and $\text{(d)}$ we show the Euler scale contributions $S_{n,m}^{\rm E}(\zeta)$, for which an excellent agreement with Euler GHD formula~\eqref{eq_ball} is found. On the other hand, in panels $\text{(b)}$ and $\text{(e)}$ the diffusive corrections $S_{n,m}^{\rm D}(\zeta)$ are compared with good agreement against the predictions of diffusive GHD \eqref{eq:diff_correction}. Finally, in panels $\textbf{(c)}$ and $\text{(f)}$ we present beyond diffusive contribution to the correlator $S_{n,m}^{(3)}(\zeta)$, visibly larger than the diffusive counterparts. The data was obtained from the fitting procedure described in the main text. The fit was performed over the interval $t \in [8,30]$, which removes fast non-hydrodynamic transient at early times. Larger errors of density correlator stem from larger fluctuations of density in the post-quench state, as witnessed with $C_{\varrho,\varrho}$ being a factor of $\approx1.5$ larger as compared to $C_{p,p}$. }
\label{fig:diff_profile}
\end{figure}
\subsection{Correlation functions and momentum-momentum Onsager matrix element}

We begin by analyzing the GGE emergent from the quench protocol outlined in the previous section, and in particular the relaxation timescales. A typical example is reported in Figure~\ref{fig:conv}.
A natural probe to test relaxation to the GGE are one-point functions, for example the field kurtosis $\kappa=\langle |\psi(t,x)|^4\rangle/\langle |\psi(t,x)|^2\rangle^2$, or the full probability distribution of the local field~\cite{Bastianello2026}. Interestingly, this limited information can be deceiving concerning the relaxation to the stationary state.
Indeed, we observe one point functions to relax on a much faster scale compared to Euler-scale two-point correlation functions, which need to be converged with high accuracy in order to later extract diffusive corrections. For the example from Fig.~\ref{fig:conv}(c), we have to take relaxation times $t_\text{relax}\gtrsim 4000$ to achieve a satisfactory convergence.

Once we have identified the correct relaxation timescale, we focus on two-point correlation functions for the density $|\psi(x,t)|^2$ and momentum $\Im[\psi^* \partial_x\psi]$, we numerically extract the diffusive correction to the dynamical structure factor and characterize non-hydrodynamic further corrections, according to the empirical law Eq.~\eqref{eq_diff} where, in agreement with the non-interacting limit and consistently with our data, we set $\alpha=3$.
In particular, we extract the expansion Eq.~\eqref{eq_diff}  from numerical data as follows. 

For each realization and time, we record the charge densities $q_n(x,t)$ (particle number and momentum) and subtract their spatial average getting $\delta {\rm q}(x,t)$. The correlator $S_{n,m}(t,x) = \langle \delta {\rm q}_n(x_0+x,t_0+t)\delta {\rm q}_m(x_0,t_0) \rangle$ is computed by averaging over all spatial origins $x_0$, time origins $t_0 \in [ t_{\rm relax},t_{\rm final}]$ (taken every $\delta t=2$ with $t_{\rm relax}=4000$ and $t_\text{fin}=12000$, after relaxation to the GGE, see Fig.~\ref{fig:conv}(c)) and realizations see Appendix~\ref{app:numerics}. We then move to the ray variable $\zeta = x/t$: for each integer $t$, the quantity $tS(t,\zeta t)$ (symmetrized in $\pm\zeta$) is averaged over bins of width $\Delta\zeta = 0.2$.
Since $\int{\rm d}x\,S_{n,m}(t,x)$ is conserved, all terms of Eq.~\eqref{eq_diff} beyond the Euler one integrate to zero over $\zeta$. At each $t$ we therefore subtract from $t\,S_{n,m}$ a $\zeta$-independent constant. This removes the finite-size offset from the correlator.
In each bin $\zeta_0$ we fit Eq.~\eqref{eq_diff}.
Statistical errors of the fit procedure follow from repeating the (linear) fit on 128 independent groups of realisations.

Our results are reported in Fig.~\ref{fig:diff_profile}: Euler correlations are, as expected, in excellent agreement with GHD predictions (Panels (a) and (d)). Next, in Panels (b) and (e), we compare diffusive corrections which also agree well with GHD predictions. Interestingly, the diffusive term is significantly smaller than the non-hydrodynamic corrections, shown in Panels (c) and (f), of an approximate factor $\sim 5-10$.
These significant non-hydrodynamic corrections make it challenging to observe diffusion: indeed, for a fixed ray $\zeta$, diffusion becomes the dominant corrections for timescales $t\gtrsim t_\text{D}\equiv | S^\text{(3)}_{n,m}(\zeta)/S^\text{D}_{n,m}(\zeta)|$. This, in turn, means that the relative diffusive correction to the structure factor is of order $\frac{1}{t_\text{D}}|S^\text{D}_{n,m}(\zeta)/S^\text{E}_{n,m}(\zeta)|=|S^\text{D}_{n,m}(\zeta)|^2/|S^\text{(3)}_{n,m}(\zeta) S^\text{E}_{n,m}(\zeta)|$ or smaller. By using as a rough estimation the largest peak in the momentum-momentum from Fig.~\ref{fig:diff_profile}, we see that diffusion begins to matter in the corrections to the structure factor only when those amount to $\lesssim 2\%$ of the signal. Similar difficulty extracting diffusive scales is observed also for other parameter choices.
\begin{figure}[t!]
    \centering
\includegraphics[width=\linewidth]{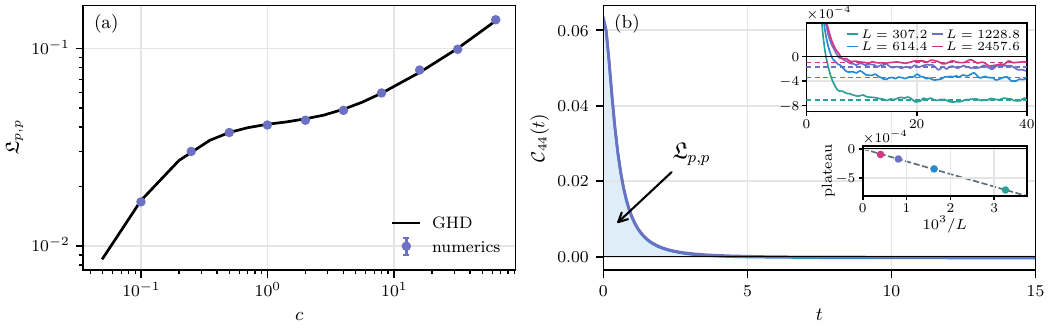}
    \caption{\textbf{Momentum-momentum matrix element of the Onsager matrix.} Panel (a): momentum-momentum Onsager matrix element $\mathfrak{L}_{p,p}$ in the post-quench state as a function of $c$. The initial state is Gaussian~\eqref{eq:gaussian} with $\varrho=0.6$ and $\sigma^2=7/15$. The predictions of the diffusive GHD~\eqref{eq:onsager_GHD} match very well the data from the integrated decay of $\mathcal{C}_{44}(t)$ correlator~\eqref{eq:onsager_decay} measured in the numerical simulation, see panel (b) for exemplary dynamics for $c=1$. For finite-system size $L$, an $1/L$ offset is observed, see inset, which is removed through standard finite-size scaling.}
    \label{fig:onsager}
\end{figure}

Next, we systematically scan different interaction strengths by keeping fixed the initial choice of the momentum distribution, and probing different values of $c$ across two orders of magnitude. Since extracting the diffusive corrections from correlation functions is challenging, we focus on the momentum-momentum coefficient of the Onsager matrix, reported in Fig.~\ref{fig:onsager} and showing perfect agreement with the diffusive GHD formula~\cite{DeNardis2019}
\begin{equation}\label{eq:onsager_GHD}
\begin{aligned}
    \mathfrak{L}^{\rm GHD}_{n,m} =& \frac{1}{2}\int \dd \lambda_1 \dd \lambda_2  \rho(\lambda_1) \rho(\lambda_2) f(\lambda_1) f(\lambda_2) |\veff(\lambda_1)-\veff(\lambda_2)| \left(\mathcal{T}^\dr(\lambda_1,\lambda_2)\right)^2 \times\\
    &\left(\frac{h^\dr_n(\lambda_2)}{\rho^t(\lambda_2)}-\frac{h^\dr_n(\lambda_1)}{\rho^t(\lambda_1)}\right)\left(\frac{h^\dr_m(\lambda_2)}{\rho^t(\lambda_2)}-\frac{h^\dr_m(\lambda_1)}{\rho^t(\lambda_1)}\right).
\end{aligned}
\end{equation}

Indeed, the momentum-momentum element of the Onsager matrix $\mathfrak{L}_{p,p}$ is comparably easier to extract from numerical data, taking advantage of the following identities.
We start from the microscopic definition
$    \mathfrak{L}_{p,p} = 2 \int_0^\infty dt  (\langle J_p(t) J_p(0) \rangle_\text{c}/L-D_{p,p})$
where $D_{p,p}$ is momentum-momentum Drude weight and $J_p$ is the integrated momentum current. In NLS, the total momentum current can be rewritten as a combination of the hamiltonian and the field kurtosis~\cite{Congy2024} $J_p(t) = \int \dd x\, (2 |\partial_x \psi(t,x)|^2 +c |\psi(t,x)|^4) = 2H -c K_4(t) $, with $K_4(t)=\int \dd x\, |\psi(t,x)|^4$. We next look at $\langle J_p(t)J_p(0)\rangle_\text{c}$ using that $H$ is conserved through the dynamics and the state is stationary, hence $\langle J_p(t)J_p(0)\rangle_c=4\langle H^2\rangle_c-4c\langle K_4(0)H\rangle_c+c^2\langle K_4(t)K_4(0)\rangle_c$. Comparing with the expression for the Onsager matrix, we conclude that $D_{p,p}=(4\langle H^2\rangle_c-4c\langle K_4(0)H\rangle_c+c^2 \lim_{t \to \infty} \langle K_4(t) K_4(0) \rangle_c)/L$, and
\be\label{eq:onsager_decay}
\mathfrak{L}_{p,p}=2c^2\int_0^\infty \dd t \lim_{L \to \infty} [\langle K_4(t)K_4(0)\rangle_\text{c} - \lim_{t \to \infty} \langle K_4(t)K_4(0)\rangle_c ]/L =  \int_0^\infty \dd t \lim_{L \to \infty} \mathcal{C}_{44}(t).
\ee
where we defined $\mathcal{C}_{44}(t)=2c^2\langle \delta K_4(t) \delta K_4(0) \rangle/L$. To evaluate $\mathfrak{L}_{p,p}$ numerically, we look at the decay of $L$-dependent  quantity $\mathcal{C}_{44}(t)$ defined with $\delta K_4=K_4(t) -\bar{K}_4$, where $\bar{K}_4$ is time average of $K_4$ within a trajectory. The finite size scaling of the plateau featured by $\mathcal{C}_{44}(t)$ is presented in the inset of Fig.~\ref{fig:onsager}(b).

In this expression, the Onsager matrix element describing diffusion is not a subleading correction, as it was for the ray-resolved correlation functions, but the dominant contribution. The correlator of Eq.~\eqref{eq:onsager_decay} relaxes on comparably shorter time scale ($t_{\rm relax}\approx 1000$ for $c=1$ as compared to $t_{\rm relax} \approx4000$ for the ray-resolved correlator). As we see in Fig.~\ref{fig:onsager}(b), the correlator decays at times of order one. This allows for many more independent time intervals as compared to full profile in the ray space, cf. Fig.~\ref{fig:diff_profile}, for which longer time windows are required to perform a fit. Additional simplification comes from looking at space-integrated observables as compared to space-resolved data. These two simplifications allow us to test the diffusive GHD to a very good accuracy.

\section{Conclusions}

Focusing on the one-dimensional integrable NLS equation in the repulsive (defocusing) regime, we studied the emergence of diffusion in hydrodynamic correlation functions, corroborating theoretical results from GHD with ab-initio microscopic numerical simulations.
In particular, in the defocusing regime the scattering kernel becomes singular and must be properly regularized when computing the diffusion operator. We retrieved the correct regularization by looking at the NLS as the classical limit of the quantum Lieb-Liniger model, yielding finite expressions for the charge-charge correlations up to the diffusive scale, for which we provide the general expressions valid for arbitrary integrable models.

Through a systematic comparison with ab-initio numerical simulations, our work also addresses the very practical questions of determining the magnitude of beyond-diffusive effects and establishing the feasibility of observing diffusion in realistic photonic experimental platforms~\cite{Suret2024}.
Pursuing this direction, two main challenges have to be addressed. The first one concerns the small magnitude of diffusive contributions, which are masked by subleading terms at intermediate time: as we discussed, correlations need to be measured with extremely high precision, facing limitations from the experimental apparatus both in the field detection and in the sheer amount of required statistics. This bottleneck can be partially overcome by considering the momentum-momentum matrix element of the Onsager matrix, which can be computed by the autocorrelation of the kurtosis, where the diffusive contribution represents the leading term.

The second challenge to face concerns the relaxation to the GGE from initial partially coherent waves (i.e. quenches from non-interacting GGEs). As we observed, the relaxation of one-point functions (which is achieved on relatively short timescales $t\sim 10$, well within experimental capabilities~\cite{Bastianello2026}) is deceiving, and much longer relaxation timescales are needed ($t\sim 10^3$) to reliably study diffusion. Alternative and more efficient ways to engineer GGEs must be considered.

While this work considers the defocusing NLS equation, a future interesting questions concerns repeating the analysis in the focusing (attractive) regime, where Euler-scale correlation functions have already been measured~\cite{Charnay2026}. It may be that in that regime diffusion has a more prominent effect on correlation functions. Moreover, the emergence of solitons --i.e. localized excitations-- compared to the delocalized radiative modes pertaining to the defocusing NLS, may provide more efficient ways to probe diffusion in the form of ``tracer diffusion", i.e. by following the evolution of a tagged soliton embedded in a bath of other modes. These measurements are experimentally feasible~\cite{Suret2023} and new theoretical advances --albeit so far formulated only for KdV-- allow to precisely detect the position of a soliton through inverse scattering method~\cite{doyon2026solitonskdvsolitongas}.

\bigskip

\noindent\textbf{Acknowledgments.} We acknowledge insightful discussion with Takato Yoshimura, Pierre Suret and Jacopo De Nardis.  We acknowledge the use of Claude Opus 5 and Opus 5.5 in code optimization and in numerical simulations. M.Ł. acknowledges
support from the National Science Centre, Poland, under the
PRELUDIUM Grant No. 2025/57/N/ST2/04184. M.P. acknowledges
support from the National Science Centre, Poland, under the
OPUS Grant No. 2022/47/B/ST2/03334. AB is supported by the ERC StG 101220476–NonErgHydro. 
Views and opinions expressed are those of the authors only and do not necessarily reflect those of the European Union or the European Research Council Executive Agency. Neither the European Union nor the granting authority can be held responsible for them. This research was carried out with the support of the Interdisciplinary Centre for Mathematical and Computational Modelling University of Warsaw (ICM UW) under computational allocation no g105-2700. This research was supported in part by the International Centre for Theoretical Sciences (ICTS) during the program Hydrodynamics, Fluctuations, and Noise in Quantum and Classical Systems (code: ICTS/hydrodynamics2025/12).
\bigskip

\noindent\textbf{Data availability.} Raw numerical data are available on Zenodo~\cite{Zenodo}. 

\appendix

\section{Correlations at the diffusive scale} \label{app:correlations}

In this section, we overview the derivation of Eq.~\eqref{eq_S_diffghd}~\cite{Doyon2018}. We imagine that at time $t=0$ the initial homogeneous GGE is perturbed by a small inhomogeneous change in the $n^\text{th}$ Lagrange potential $\beta_n\to \beta_n +\delta \beta_n(x)$, where the small perturbation $\delta\beta_n(x)$ is centered in zero, symmetric for simplicity, and with a typical width $\ell$. For example, it can be thought as a Gaussian profile, but its exact shape is not relevant for what follows. Then, we measure the $m^\text{th}$ charge at time $t$. Expanding $\langle {\rm q}_m(t,x)\rangle_{\beta_n+\delta \beta_n}$ for small $\delta \beta_n$, at the linear order we readily obtain $\langle {\rm q}_m(t,x)\rangle_{\beta_n+\delta\beta_n}\simeq \langle {\rm q}_m(t,x)\rangle_{\beta_n}-\int \dd y\, \delta \beta_n(y)\langle {\rm q}_m(t,x){\rm q}_n(0,y)\rangle_\text{c}$. If one would shrink the width of the perturbation $\ell\to 0$, the sought correlator would be retrieved. However, we have in contrast to focus on the opposite regime of large $\ell$ to employ hydrodynamics and describe the evolution of $\langle {\rm q}_m(t,x)\rangle_{\beta_n+\delta\beta_n}$ propagating from the initial perturbed state. At $t=0$, we are naturally tempted to use local density approximation (LDA), but corrections can be foreseen due to the finite length-scale $\ell$ which, once propagated in time, may mask the diffusive contribution in Eq.~\eqref{eq_diff}. In the $1/\ell$ expansion around the LDA approximation, the zeroth order $\mathcal{O}(\ell^0)$ results in the ballistic contribution. A term $\mathcal{O}(\ell^{-1})$ would be dangerous, since once propagated ballistically in time would result in $\mathcal{O}(1/t)$ contribution, namely of the same order of the expected diffusive term. If this would be the case, then the approach to the ballistic scale would not be governed by hydrodynamics only, but receive additional non-universal microscopic contributions. Luckily, corrections to the LDA approximation enters at the next order $\mathcal{O}(\ell^{-2})$~\cite{Riggio2022} and thus, at large times, would manifest in higher order $1/t$ corrections in Eq.~\eqref{eq_diff}.
We therefore reach $\langle {\rm q_m}(0,x)\rangle_{\beta_n+\delta \beta_n}=\langle {\rm q_m}(0,x)\rangle_{\beta_n}+  \int \dd\lambda\, h_m(\lambda)\delta\rho(\lambda,0,x)$, with $\delta \rho$ the small variation caused by $\delta \beta_n$ in $\rho$. Through manipulating the definition of $\rho^t$, we can reach an equivalent expression in terms of the filling function $\langle {\rm q_m}(0,x)\rangle_{\beta_n+\delta \beta_n}=\langle {\rm q_m}(0,x)\rangle_{\beta_n}+ \int \dd\lambda\, h^\dr_m(\lambda)\rho^t(\lambda) \delta \vartheta(\lambda,0,x)$.
As the next step, we compute $\langle {\rm q_m}(t,x)\rangle_{\beta_n+\delta \beta_n}$ let the initial profile to evolve $\delta \vartheta(\lambda,0,x)\to \delta \vartheta(\lambda,t,x)$, where we employ the diffusive equation~\eqref{eq_diff_GHD} 
\be\label{eq_fillev}
\delta\vartheta(\lambda,t,x)=\int \dd y \int \frac{\dd k}{2\pi}\,  e^{ik(x-y)}\int\dd\lambda' \,\exp\left[-(i v^\eff\mathbb{1}+\frac{1}{2}k\tilde{\mathfrak{D}})kt\right]_{\lambda,\lambda'} \delta \vartheta(\lambda', 0,y)\, .
\ee
We finally explicitly relate the variation of the filling fraction to the Lagrange multiplier, within the LDA assumption, from Eq.~\eqref{eq_TBA} $\delta \vartheta(\lambda',0,y)=-\delta \beta_n(y)h^\dr_n(\lambda') \vartheta(\lambda') f(\lambda')$.
Plugging this last equality in Eq.~\eqref{eq_fillev} and then in the expansion for $\langle {\rm q}_m(t,x)\rangle_{\beta_n+\delta \beta_n}$, we retrieve the TBA expression for $\int \dd y\, \delta \beta_n(y)\langle {\rm q}_m(t,x){\rm q}_n(0,y)\rangle_\text{c}$. As a last step, we take the large distance limit in such a way, at the scale we are interested, we can neglect the fluid cell length-scale $\ell$. We remark once again that, in this operation, we discard $\mathcal{O}(\ell^{-2})$ terms that contribute beyond diffusive scales.
Putting everything together, we reach Eq.~\eqref{eq_S_diffghd}.

\section{Comparison with known results for structure factors in Lieb-Liniger at strong coupling from Ref.~\cite{Granet2021}}\label{app:LLlargec}
In this Appendix we compare our predictions for the leading beyond Euler scale contribution to density-density correlation with the form-factor approach developed at large coupling in the Lieb-Liniger model.
The Ref.~\cite{Granet2021} has found that (see Eq. (200) therein)
\be\label{eq:EGcorr}
\mathcal{S}^{\rm D, E\&G}_{0,0}(\zeta) = \frac{\pi^2}{c^2} \left[12 (\rho \rhoh)^2(\lambda^*) + 8 (\rho \rhoh)'(\lambda^*) \int \dd \lambda \text{sgn}(\lambda^*-\lambda) (\rho\rhoh)(\lambda)+2(\rho \rhoh)''(\lambda^*) \int \dd \lambda|\lambda^*-\lambda|(\rho\rhoh)(\lambda)\right]\, ,
\ee
with $\rho^h(\lambda)=\rho^t(\lambda)-\rho(\lambda)$ and $2\lambda^*=\zeta(1+2 \frac{\varrho}{c})$.
In what follows we specify Eq.~\eqref{eq:diff_correction} to the case of large-coupling limit of Lieb-Liniger model. We denote the density  $\varrho= \int \dd \lambda \rho(\lambda)$, the effective velocity is $\veff(\lambda) = 2 \lambda/(1+2\varrho/c)$. Moreover, the statistical factor is $f= 1- \vartheta$ and hole density is $\rhoh = \rhot-\rho=\rhot(1-\vartheta)=\rhot f$ meaning that $\rho f=\vartheta\rhoh$. In the large $c$ limit $\rhot(\lambda) =1^\dr(\lambda)/(2 \pi)= (1+\frac{2\varrho}{c})/(2 \pi)$, hence $\rho f= 2 \pi \rho \rho^h/(1+\frac{2\varrho}{c})$. We also note that $\mathcal{T}^\dr(\lambda,\lambda') = \frac{1}{\pi c}$. Thus we find that
\begin{equation}
    \tilde{W}(\lambda,\lambda') = \frac{8 \pi}{(1+\frac{2\varrho}{c})^4 c^2}  (\rho \rhoh)(\lambda)|\lambda-\lambda'|, \qquad \mathfrak{S}_{0,0}(\lambda,\lambda') = 2\pi \left(1+\frac{2\varrho}{c}\right) (\rho \rho^h)(\lambda')
\end{equation}
We plug this into the formula~\eqref{eq:diff_correction} and after elementary operations exactly recover the formula~\eqref{eq:EGcorr}.

\section{Numerical methods for microscopic simulations}\label{app:numerics}
The simulations are performed in a box with length $L$, with periodic boundary conditions. We split the space into $N$ points with spacing $a= L/N$. Dynamics of the field $\psi$ is obtained from integration EOMs with 4-th order split-step Fourier method, where evolution from the kinetic part of the Hamiltonian is performed in momentum space and that of interaction part in the real space. 

\be
\psi(t,x)=\psi_0(t,x)\to \psi_1(x)\to\psi_2(x)\to\psi_3(x)\to\psi_4(x)=\psi(t+\Delta t,x)
\ee

where we denote with hats the fields in the momentum space, and we conventionally restrict the lattice momentum to $k\in [-\pi,\pi]$
\be
\hat{\psi}_j'(k)=e^{-i A_j a^{-2}\Delta t k^2}\hat{\psi}_{j-1}(k)\, ,
\hspace{2pc}
\psi_j(x)=\exp[-i2c B_j \Delta t |\psi'_{j}(x)|^2]\psi'_{j}(x)
\ee
with the choice
\begin{eqnarray}
A_1=\frac{u}{2}\, ,\hspace{2pc} && B_1=u\nonumber\\
A_2=(1.0-u)/2\, ,\hspace{2pc} && B_2=1-2u \nonumber\\
A_3=A_2\, , \hspace{2pc}&& B_3=u\nonumber\\
A_4=\frac{u}{2}\, , \hspace{2pc}&& B_4=0;
\end{eqnarray}
where $u=\frac{1}{2-2^{1/3}}$

We monitor the convergence by checking the accuracy of conservation laws, such as particle number and energy. Although the discretised dynamics is not exactly integrable, we checked the convergence of all observables evolving the same initial fields with smaller $a$ and $\delta t$ does not change the results significantly. Initial fields are sampled as $\psi(0,x)=L^{-1/2}\sum_j a_j e^{ik_jx}$, $k_j=2\pi j/L$, with independent complex Gaussian amplitudes $\langle a_ja^*_{j'}\rangle=n(k_j)\delta_{jj'}$. Only modes with $|k|<6$ are drawn.

Lastly, in the table below we give the simulation parameters for the data presented in the main text.

\begin{table}[h]
\centering\small\setlength{\tabcolsep}{4.5pt}
\begin{tabular}{@{}l l r r l l l r@{}}
\toprule
 & $c$ & $L$ & $N$ & $a$ & $\Delta t$ & $t_{\rm relax}$, $t_{\rm final}$ & realisations\\
\midrule
Fig.~1(b) & 0.1 & 2457.6 & 8192 & 0.3 & 0.01 & 0, 8000 & 100\\
 & 0.25 & 1228.8 & 4096 & 0.3 & 0.01 & 0, 8000 & 100\\
 & 0.5, 1 & 1228.8 & 4096 & 0.3 & 0.01 & 0, 6000 & 100\\
 & 2 & 614.4 & 4096 & 0.15 & 0.005 & 0, 6000 & 100\\
 & 8 & 614.4 & 6144 & 0.1 & 0.0025 & 0, 3000 & 100\\
\midrule
Fig.~1(c) & 1 & 4915.2 & 16384 & 0.3 & 0.01 & legend & 12\,800\\
\midrule
Fig.~2 & 1 & 4915.2 & 16384 & 0.3 & 0.01 & 5000, 12000 & 12\,800\\
\midrule
Fig.~3 & 0.1 & 2457.6 / 1228.8 & 8192 / 4096 & 0.3 & 0.01 & 2000, 7000 & 800 / 750\\
 & 0.25 & 1228.8 / 614.4 & 4096 / 2048 & 0.3 & 0.01 & 2000, 7000 & 1925 / 1225\\
 & 0.5 & 1228.8 / 614.4 & 4096 / 2048 & 0.3 & 0.01 & 1000, 6000 & 900 / 725\\
 & 1 & 1228.8 / 614.4 & 4096 / 2048 & 0.3 & 0.01 & 1000, 6000 & 725 / 600\\
 & 2 & 614.4 / 307.2 & 4096 / 2048 & 0.15 & 0.005 & 1000, 6000 & 675 / 650\\
 & 4 & 614.4 / 307.2 & 4096 / 2048 & 0.15 & 0.005 & 1000, 6000 & 400 / 400\\
 & 8 & 614.4 / 307.2 & 6144 / 3072 & 0.1 & 0.0025 & 1000, 6000 & 275 / 275\\
 & 16 & 614.4 / 307.2 & 8192 / 4096 & 0.075 & 0.00125 & 700, 3200 & 275 / 275\\
 & 32 & 614.4 / 307.2 & 12288 / 6144 & 0.05 & 0.000625 & 500, 1750 & 275 / 275\\
 & 64 & 614.4 / 307.2 & 16384 / 8192 & 0.0375 & 0.00025 & 350, 975 & 275 / 275\\
\bottomrule
\end{tabular}
\caption{Simulation parameters used to obtain different observables in the figures of the main text.}
\label{tab:runs}
\end{table}

\section{Numerical methods for GHD}
\label{app_GHD}
GHD expression requires the solution to equations which cannot be solved analytically, and are thus performed numerically. We consider a large cutoff for the rapidity space $\lambda \in [-\Lambda,\Lambda]$ that is then discretized with spacing $\Delta \lambda$. In principle, inhomogenoeus discretizations are also possible, but for our purposes we consider flat discretizations only. Let $\lambda_j$ be the rapidities at the center of each intervals.
The density of state is discretized as $\rho(\lambda)\to \rho_j\equiv \rho(\lambda_j)$ and the same discretization holds for all other relevant functions. Dressing integrals are discretized through exact integration of the scattering kernel, which guarantee to handle correctly its singular behavior
\be
\int \dd\lambda' \, \mathcal{T}(\lambda-\lambda') \tau(\lambda')\to  \sum_{j'} \tau_{j'}\int_{\lambda_{j'}-\Delta /2}^ {\lambda_{j'}+\Delta /2}\dd\lambda' \, \mathcal{T}(\lambda_j-\lambda') \, .
\ee
This discretization is efficient for any smooth function $\tau(\lambda)$, but it is too naive when applied to the very singular scattering kernel. To solve this discretization problem, first of all we work with the dressing of the Dirac delta $\delta^\dr(\lambda,\lambda')$ which features only a mild logarithmic singularity. Secondly, we take advantage of the splitting into its singular and regular part, tabulating the analytical solution $\delta^\dr_\text{sing}$
\eqref{eq_Sol_deltasing} and numerically solving with the above discretization the integral equation for the regular part
\eqref{eq:delta_reg}.
A final comment concerns the density of state, which is numerically determined from the field configurations through Eq.~\eqref{eq_rho_field}. Since $\rho(\lambda)$ is numerically sampled, it inherently has some small fluctuations between different bins (which are suppressed as the number of samples is increased). Even though the tabulated $\rho(\lambda)$ may appear smooth, spurious oscillations can be magnified when convoluted with $\mathcal{T}$ aiming to obtain the filling function, especially is small discretizations $\Delta \lambda$ are considered. To avoid this problem, we smoothen the raw data of $\rho(\lambda)$ by convoluting it with a narrow filter $\sim \exp(-(\eta/\sigma_\eta)^8)$. We checked the convergence with the width of this filter.

\bibliography{biblio}
\end{document}